\documentclass[conference]{IEEEtran}
\IEEEoverridecommandlockouts

\usepackage{cite}
\usepackage{amsmath,amssymb,amsfonts}
\usepackage{bbm}
\usepackage{color}
\usepackage{textcomp}
\usepackage{xcolor}
\usepackage{enumerate}
\usepackage[shortlabels]{enumitem}
\usepackage{hyperref}
\usepackage{cleveref}
\hypersetup{hidelinks=true}
\usepackage{algorithm,algorithmic}
\usepackage{soul}
\usepackage[normalem]{ulem}
\usepackage{booktabs}
\usepackage{graphicx}
\usepackage{psfrag}
\usepackage{url}
\usepackage{array}
\usepackage{mathtools}
\usepackage{epstopdf}
\usepackage{amsthm,empheq,mhsetup}
\usepackage{setspace}
\usepackage{amscd}
\usepackage{mathrsfs}
\usepackage{epsfig}
\usepackage{float}
\usepackage{pgf}
\usepackage{pgfplots}
\usepackage{tikz}
\usetikzlibrary{spy}
\usepackage{eqparbox}
\usepgfplotslibrary{groupplots}
\usetikzlibrary{decorations.pathreplacing,calligraphy}
\usetikzlibrary{shapes.geometric}
\usepackage{flushend}
\usepackage{glossaries}
\usepackage{glossaries-extra}
\usepackage{gensymb}
\usepackage{eso-pic}

\newtheorem{proposition}{Proposition}

\DeclareMathOperator{\trace}{Tr}
\DeclareMathOperator*{\argmax}{argmax}

\setabbreviationstyle[acronym]{long-short}
\newacronym{fwa}{FWA}{fixed wireless access}
\newacronym{mimo}{MIMO}{multiple-input multiple-output}
\newacronym{5g}{5G}{fifth generation}
\newacronym{iid}{i.i.d}{independent and identically distributed}
\newacronym{bs}{BS}{base station}
\newacronym{ue}{UE}{user equipment}
\newacronym{ap}{AP}{access point}
\newacronym{cpu}{CPU}{central processing unit}
\newacronym{upa}{UPA}{uniform planar array}
\newacronym{los}{LoS}{line-of-sight}
\newacronym{awgn}{AWGN}{additive white Gaussian noise}
\newacronym{isp}{ISP}{internet service provider}
\newacronym{mmse}{MMSE}{minimum mean square error}
\newacronym{mse}{MSE}{mean square error}
\newacronym{zf}{ZF}{zero-forcing}
\newacronym{mrc}{MRC}{maximum ratio combiner}
\newacronym{mrt}{MRT}{maximum ratio transmission}
\newacronym{se}{SE}{spectral efficiency}
\newacronym{csi}{CSI}{channel state information}
\newacronym{snr}{SNR}{signal-to-noise ratio}
\newacronym{sinr}{SINR}{signal-to-interference-plus-noise ratio}
\newacronym{tdd}{TDD}{time-division duplexing}
\newacronym{ul}{UL}{uplink}
\newacronym{dl}{DL}{downlink}
\newacronym{cli}{CLI}{cross-link interference}
\newacronym{inai}{InAI}{inter-AP interference}
\newacronym{inui}{InUI}{inter-user interference}
\newacronym{fim}{FIM}{Fisher information matrix}

\DeclareMathOperator{\EEE}{\mathbb{E}}

\DeclareMathOperator{\cov}{\mathrm{Cov}}

\DeclareMathOperator{\C}{\mathbb{C}}

\DeclareMathOperator{\w}{\mathbf{w}}

\DeclareMathOperator{\h}{\mathbf{h}}

\DeclareMathOperator{\J}{\mathbf{J}}
\DeclareMathOperator{\R}{\mathcal{R}}
\DeclareMathOperator{\RRR}{\mathbb{R}}

\DeclareMathOperator{\CN}{\mathcal{CN}}

\DeclareMathOperator{\bb}{\mathbf{b}}

\DeclareMathOperator{\CC}{\mathbf{C}}

\DeclareMathOperator{\e}{\mathbf{e}}

\DeclareMathOperator{\II}{\mathbf{I}}

\DeclareMathOperator{\x}{\mathbf{x}}

\DeclareMathOperator{\y}{\mathbf{y}}

\DeclareMathOperator{\U}{\mathbf{U}}

\DeclareMathOperator{\g}{\mathbf{g}}

\DeclareMathOperator{\0}{\mathbf{0}}

\DeclareMathOperator{\pphi}{\boldsymbol{\phi}}

\DeclareMathOperator{\THeta}{\boldsymbol{\theta}}

\DeclareMathOperator{\LAMBDA}{\boldsymbol{\Lambda}}

\DeclareMathOperator{\MU}{\boldsymbol{\mu}}

\DeclareMathOperator{\nul}{\mathrm{null}}

\makeatletter
\newcommand\fs@spaceruled{\def\@fs@cfont{\bfseries}\let\@fs@capt\floatc@ruled
	\def\@fs@pre{\vspace{0.5\baselineskip}\hrule height.7pt depth0pt \kern2pt}%
	\def\@fs@post{\kern2pt\hrule\relax}%
	\def\@fs@mid{\kern2pt\hrule\kern2pt}%
	\let\@fs@iftopcapt\iftrue}

\newsavebox\myboxA
\newsavebox\myboxB
\newlength\mylenA
\newcommand*\mybar[2][0.66]{
	\sbox{\myboxA}{$\m@th#2$}
	\setbox\myboxB\null
	\ht\myboxB=\ht\myboxA
	\dp\myboxB=\dp\myboxA
	\wd\myboxB=#1\wd\myboxA
	\sbox\myboxB{$\m@th\overline{\copy\myboxB}$}
	\setlength\mylenA{\the\wd\myboxA}
	\addtolength\mylenA{-\the\wd\myboxB}
	\ifdim\wd\myboxB<\wd\myboxA
	\rlap{\hskip 0.5\mylenA\usebox\myboxB}{\usebox\myboxA}
	\else
	\hskip -0.5\mylenA\rlap{\usebox\myboxA}{\hskip 0.5\mylenA\usebox\myboxB}
	\fi}

\makeatother

\usepackage{tkz-euclide}
\tikzset{
	bs/.pic = {                                      
		\draw[line width = 1pt,-round cap] (0,0.4\R) -- (-0.2\R,-0.2\R);
		\draw[line width = 1pt,-round cap] (0,0.4\R) -- (0.2\R,-0.2\R);
		\draw[line width = 1pt] (-0.2\R,-0.2\R) -- (0.133\R,0);
		\draw[line width = 1pt] (0.2\R,-0.2\R) -- (-0.133\R,0);
		\draw[line width = 1pt,-round cap] (-0.133\R,0) -- (0.067\R,0.2\R);
		\draw[line width = 1pt,-round cap] (0.133\R,0) -- (-0.067\R,0.2\R);
		\draw[line width = 1pt,-round cap] (-0.213\R,0.4\R) -- (0.213\R,0.4\R);
		\draw[line width = 1pt,-round cap] \foreach \x in {-0.21, -0.14,...,0.22} {(\x\R,0.4\R) -- (\x\R,0.47\R)};
		\node (dim) at (0,0)  [align=center,minimum width=0.5\R,minimum height=1\R] {};
	},
}

\tikzset{
	user/.pic = {     
		\draw[rounded corners=0.02\R] (-0.09\R,-0.17\R) rectangle (0.09\R,0.17\R) ;                     
		\draw[fill=gray] (-0.08\R,-0.12\R) rectangle (0.08\R,0.12\R);                          
		\draw[rounded corners=0.005\R] (-0.04\R,0.14\R) rectangle (0.04\R,0.15\R);                     
		\draw (0,-0.14\R) circle (0.012\R) ; 
		\node (dim) at (0,0)  [align=center,minimum width=0.2\R,minimum height=0.3\R] {};
	}
}

\tikzset{
repeater/.pic={
\draw[rounded corners=1pt,line width=0.8pt](-0.22\R,-0.08\R) rectangle (0.22\R,0.07\R);
\draw[line width=0.8pt](-0.15\R,0.075\R)--(-0.15\R,0.18\R);
\draw[line width=0.8pt](0.15\R,0.075\R)--(0.15\R,0.18\R);
\fill(-0.15\R,0.18\R) circle (0.012\R);
\fill(0.15\R,0.18\R) circle (0.012\R);
\draw[line width=0.7pt](-0.195\R,0.21\R)..controls(-0.185\R,0.245\R)and(-0.115\R,0.245\R)..(-0.105\R,0.21\R);
\draw[line width=0.7pt](-0.22\R,0.23\R)..controls(-0.20\R,0.285\R)and(-0.10\R,0.285\R)..(-0.08\R,0.23\R);s
\draw[line width=0.7pt](0.105\R,0.21\R)..controls(0.115\R,0.255\R)and(0.185\R,0.255\R)..(0.195\R,0.21\R);
\draw[line width=0.7pt](0.08\R,0.23\R)..controls(0.10\R,0.285\R)and(0.20\R,0.285\R)..(0.22\R,0.23\R);
\node(dim)at(0,0)[align=center,minimum width=0.2\R,minimum height=0.3\R]{};
}
}

\allowdisplaybreaks
\begin{document}

\AddToShipoutPictureBG*{
	\AtPageLowerLeft{
		\put(\LenToUnit{\dimexpr(\paperwidth-\textwidth)/2\relax},\LenToUnit{0.4in}){
			\parbox[b]{\textwidth}{\footnotesize\centering \textcopyright\,2026 IEEE. Personal use of this material is permitted. Permission from IEEE must be obtained for all other uses, including reprinting/republishing this material for advertising or promotional purposes, collecting new collected works for resale or redistribution to servers or lists, or reuse of any copyrighted component of this work in other works.}
		}
	}
}

\title{On Channel Estimation in Repeater-Assisted MIMO
\\
\thanks{This work was partially supported by the Wallenberg AI, Autonomous Systems and Software Program (WASP) funded by the Knut and Alice Wallenberg Foundation, and partially supported by the Excellence Center at Link\"oping-Lund in Information Technology (ELLIIT).}
}

\author{
\IEEEauthorblockN{
Martin Andersson,
Anubhab Chowdhury and
Erik G. Larsson
}
\IEEEauthorblockA{Department of Electrical Engineering (ISY), Link\"{o}ping University, 581 83 Link\"{o}ping, Sweden}

Email: \{martin.b.andersson, anuch87, erik.g.larsson\}@liu.se
}

\maketitle

\begin{abstract}
    We study channel estimation in a single-cell repeater-assisted \gls{mimo} system with one \gls{ap}, one user, and one dual-antenna repeater. The user transmits uplink pilots for channel estimation. These pilots are received by the repeater, before being amplified and retransmitted together with the repeater's internally induced noise. This noise causes the effective covariance of the received pilot signal at the \gls{ap} to depend on the unknown repeater-\gls{ap} channel. We formulate a maximum-likelihood problem for estimation of the individual user-\gls{ap}, user-repeater, and repeater-\gls{ap} channels, and characterize its identifiability. Specifically, we show that all three channels are not jointly identifiable due to a phase ambiguity between the user-repeater and repeater-\gls{ap} channels. We derive closed-form estimators and calculate Cramér-Rao lower bounds for parsimonious channel parameterizations.
\end{abstract}

\glsresetall

\section{Introduction}

Network-controlled repeaters, hereafter referred to as \textit{repeaters}, are simple, low-cost devices capable of receiving, amplifying, and almost instantaneously retransmitting incident waveforms, effectively acting as active scatterers~\cite{Sara_Vieira_Erik_Mag, Yiming_PIMRC, Ozan_repeaters}. In repeater-assisted (massive) cellular \gls{mimo}, these repeaters are deployed in conventional cellular \gls{mimo} networks to improve macro-diversity, cell-edge coverage, and effective channel rank, without any additional distributed baseband processing or fronthaul overhead \cite{Byoung_Magazine, Sergiy_WCL, 2005_repeater_cellular, Sara_Vieira_Erik_Mag, Bai_TWC_repeater, Erik_WCL, 2010_repeater_LoSMIMO}. Repeaters can be band-selective and thus compatible with multi-operator cellular networks, and have been considered in the 5G NR standardization since $3$GPP Release $18$~\cite{3gpp}.

Dense deployments of repeaters and associated signal processing challenges, such as inter-repeater interactions and reciprocity calibration, have recently been investigated in \cite{Sara_Vieira_Erik_Mag, Bai_TWC_repeater, Erik_WCL}. Moreover, studies on the compatibility of repeaters with next-generation physical layer technologies, such as integrated sensing and communication (ISAC) \cite{Anubhab_Erik_ISAC_Repeater} and dynamic time-division duplexing~\cite{Martin_Anubhab_Erik_ICASSP}, have revealed promising outcomes. 

Early studies on repeater-assisted MIMO~\cite{Sara_Vieira_Erik_Mag, Bai_TWC_repeater} proposed a transparent deployment of repeaters, where conventional \gls{mimo} processing is applied without explicitly considering the repeaters. Such operation does not require any \gls{csi} to the repeaters; it is sufficient to know the \emph{composite} channel to each user (i.e., the sum of the direct link and the paths via the repeaters). The composite channels can be estimated by standard uplink pilot transmission~\cite{Bai_TWC_repeater}. 

Although knowledge of the composite channels is sufficient for pure TDD-based data transmission, explicit estimates of the \emph{individual} channels (i.e., from users to repeaters, from users to \glspl{ap}, and from repeaters to \glspl{ap}) are required in some scenarios. For example, \cite{Anubhab_Erik_ISAC_Repeater} relies on knowledge of the individual channels for repeater-assisted ISAC, whereas \cite{Ozan_repeaters} and \cite{Martin_Anubhab_Erik_ICASSP} use such knowledge for spectral efficiency optimization. The individual channels can potentially also be used for intelligent beamforming, interference nulling, et cetera. 

It is more challenging to estimate the individual channels than the composite channel. But none of the papers cited above consider estimation of those channels; they are assumed to be perfectly known. The paper~\cite{Kohei_Eusipco} includes uncertainty in the (individual) channel knowledge, but the uncertainty is modeled statistically without considering any specific channel estimation scheme. To the best of our knowledge, the only paper that discusses estimation of the individual channels in repeater-assisted \gls{mimo} is~\cite{Bai_TWC_repeater}. However, the scheme proposed therein requires the repeaters to be capable of transmitting pilot signals, which is undesirable as it increases their cost and entails an additional overhead for pilot transmission. The same paper also neglects that repeaters induce noise, making the proposed scheme suboptimal in scenarios with noisy repeaters.

In this paper, we study estimation of the individual user-\gls{ap}, user-repeater, and repeater-\gls{ap} channels via pure uplink pilot transmission and with noisy repeaters, which causes the compound noise covariance of the pilot signal received at the \gls{ap} to depend on the unknown repeater-\gls{ap} channel. Specifically, we show that all channels are not jointly identifiable due to a phase ambiguity between the user-repeater and repeater-\gls{ap} channels, and that at least two different repeater gains must be used during the pilot transmission to avoid an additional complex-valued scale ambiguity. Thereafter, we present parsimonious channel parameterizations that yield identifiable maximum-likelihood problems. We obtain closed-form channel estimates by solving the maximum-likelihood problems, and calculate the corresponding Cramér-Rao lower bounds (CRLBs).

\section{System Model and Pilot Transmission}

\begin{figure}[t]
    \centering
    \begin{tikzpicture}
		\newdimen\R
		\R=1.75cm
		
		\draw (-1,0) pic (ap) {bs} node [yshift=11mm] {AP: $M$ antennas} ;
        \draw (2,-2.5) pic[scale=2,transform shape] (rep) {repeater} node[yshift=-6mm]{Repeater};
        \draw (4.5,0) pic (ue) {user} node [yshift=6mm] {User} ;
		\draw[blue,thick,->]([xshift=5mm,yshift=1.9mm]repdim.center)to[out=-140,in=-40]node[midway,below=-0.8mm]{$\alpha_n$}([xshift=-5mm,yshift=1.9mm]repdim.center);
		\draw[black,thick,<-]([xshift=4mm,yshift=10mm]repdim.east) to node [align=center,midway,yshift=-1mm,xshift=6mm]{$f \in \C$} ([yshift=-1mm]uedim.south);
        \draw[black,thick,<-]([xshift=0mm,yshift=5mm]apdim.east) to node [align=center,midway,xshift=-5mm,yshift=-5mm]{$\h \in \C^{M}$} ([xshift=-4mm,yshift=10mm]repdim.west);
        \draw[black,thick,<-]([xshift=1mm,yshift=7mm]apdim.east) to node [align=center,midway,xshift=4mm,yshift=3mm]{$\g \in \C^{M}$} ([xshift=-1mm]uedim.west);
   
    \end{tikzpicture}
    \caption{(Dual-antenna) repeater-assisted \gls{mimo} system operating in uplink.}
    \label{Fig:system}
\end{figure}
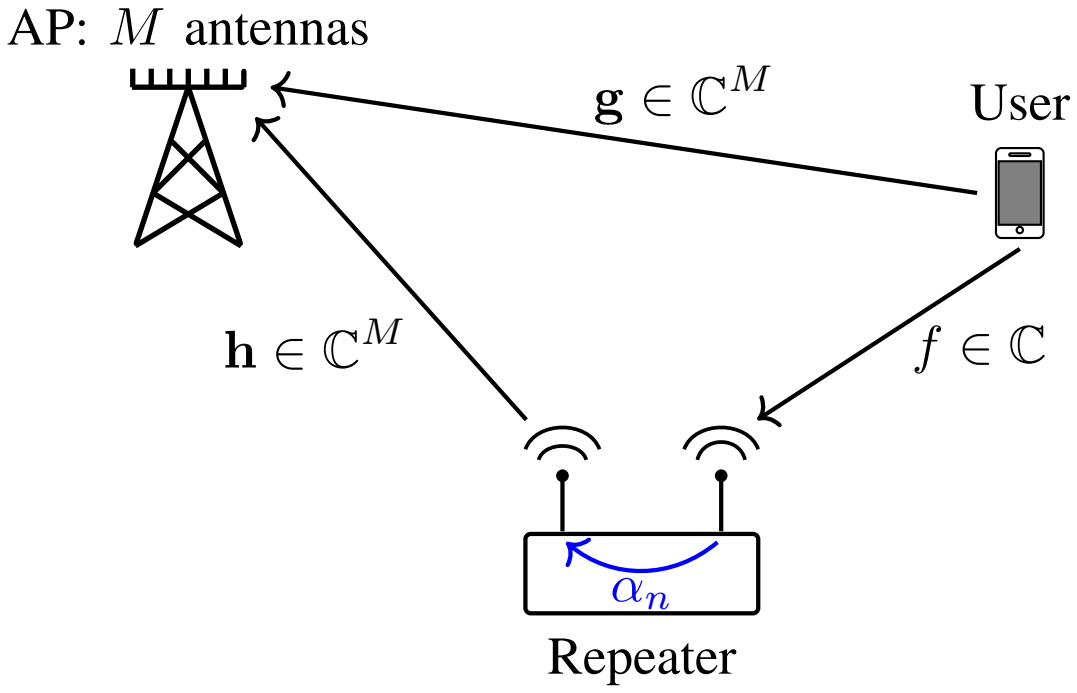

We consider a single-cell repeater-assisted MIMO system in which a single-antenna user communicates with an $M$-antenna AP, assisted by a dual-antenna repeater.\footnote{The succeeding analysis for channel estimation is not restricted to a single user, so long as the users are assigned orthogonal pilot sequences. However, to avoid additional notation, we present the analysis for the single-user case.} Denote the channel from the user to the AP by $\g \in \C^M$, the channel from the user to the repeater by $f \in \C$, and the channel from the repeater to the AP by $\h \in \C^M$. The system model is illustrated in Fig.~\ref{Fig:system}. Throughout, all channels are treated as deterministic unknowns and follow a block-fading model with 
a coherence interval length of $\tau$ samples.

\subsection{Uplink Pilot Transmission}

We use $\tau_{\text{p}} < \tau$ samples, indexed by $n \in \{ 1,\dots,\tau_{\text{p}} \}$, for uplink channel estimation in each coherence interval. In sample $n$, the user transmits the pilot symbol $\phi_n \in \C$, where $\sum_{n=1}^{\tau_\text{p}}|\phi_n|^2 = \tau_{\text{p}}$. The repeater receives $\sqrt{\rho} f \phi_n$ and retransmits $\alpha_n \left( \sqrt{\rho} f \phi_n + v_n \right)$, where $\alpha_n \geq 0$ is the repeater gain (in general, the repeater gain can be complex-valued by also including a phase shift, but here we only consider amplification), $\rho > 0$ is the uplink \gls{snr}, and $v_n\sim\CN(0,\sigma^2)$ is the noise induced by the repeater.

In theory, the repeater gains $\{ \alpha_n \}$ can vary in each pilot sample $n$. However, this is impractical; rapid variations of the gain give rise to transients in the power amplifier. Moreover, the repeater would require a frequency-dependent gain to deal with pilot samples on different subcarriers in the same time slot. A practical implementation would use one or a few distinct repeater gains in each pilot transmission phase. We show later that two distinct repeater gains are sufficient. 

Further, the repeater gain is upper bounded by the repeater's maximal output power $P_\text{max}$: $\EEE\{|\alpha_n(\sqrt{\rho}f\phi_n+v_n)|^2\}=\alpha_n^2(\rho|f\phi_n|^2+\sigma^2)\leq P_\text{max}$, i.e., 
\begin{align}
    \label{eq:alpha}
    0\leq\alpha_n\leq\sqrt{P_\text{max} / (\rho|f\phi_n|^2+\sigma^2)}.
\end{align}
The upper bound of \eqref{eq:alpha} is unknown; it depends on $f$. Hence, a conservative bound must be used in practice.

\subsection{Received Pilot Signal at the AP}

The pilot signal received by the AP in sample $n$ is
\begin{align}
    \label{yn}
    \nonumber
    \y_n & \triangleq \underbrace{\vphantom{\sum}\sqrt{\rho} \g \phi_n}_{\text{From user}} + \underbrace{\vphantom{\sum}\alpha_n \left( \sqrt{\rho} f \phi_n + v_n \right) \h}_{\text{From repeater}} + \underbrace{\vphantom{\sum}\w_n}_{\text{Noise}}
    \\
    & = \sqrt{\rho} (\g + \alpha_n f \h) \phi_n + \alpha_n v_n \h + \w_n,
\end{align}
where $\w_n \sim \CN( \0, \II_M)$ is the receiver noise at the \gls{ap}. The two noise terms in \eqref{yn} are independent complex Gaussian. Hence, ${\y_n \sim \CN(\MU_n, \CC_n)}$, where
\begin{align}
    \label{mu}
    \MU_n(f,\g,\h) & \triangleq \EEE \{ \y_n \} = \sqrt{\rho} (\g + \alpha_n f \h) \phi_n,
    \\
    \label{C}
    \CC_n(\h) & \triangleq\cov\{\y_n\}=\alpha_n^2\sigma^2\h\h^H+\II_M.
\end{align}
Note that the covariance matrix of the received pilot signal is unknown (since the amplified repeater noise propagates over the unknown repeater-\gls{ap} channel). All parameters except the channels ($f$, $\g$, and $\h$) are known to the \gls{ap}. Since $\{ \y_n \}$ are mutually independent, their joint probability density function parameterized by the unknown channels $f$, $\g$, and $\h$, is
\begin{align}
    \label{py}
    p(\{ \y_n \} ; f, \g, \h) \triangleq \prod_{n=1}^{\tau_{\text{p}}} \dfrac{\pi^{-M}}{ \det(\CC_n)} e^{-(\y_n - \MU_n)^H \CC_n^{-1} (\y_n - \MU_n)}.
\end{align}
From \eqref{py}, it is straightforward to estimate the composite channel $\g + \alpha f \h$ (in this case the repeater gain should not be varied over time, i.e., $\alpha_n = \alpha \ \forall n$). This is sufficient for the transparent repeater operation envisioned in~\cite{Sara_Vieira_Erik_Mag}. In this paper, we estimate the individual channels $\{ f, \g, \h \}$, which is more challenging. We formulate a maximum-likelihood problem:
\begin{align}
    \label{ML}
    \{ \hat{f}, \hat\g, \hat\h \} = \argmax_{\{ f,\g,\h \}} \quad  \log p(\{ \y_n \} ; f, \g, \h),
\end{align}
where for the objective it holds:
\begin{align}
    \label{llh}
    \nonumber
    & -\log p(\{ \y_n \} ; f, \g, \h)
    \\
    & \propto \sum_{n=1}^{\tau_{\text{p}}} \Big( (\y_n - \MU_n)^H \CC_n^{-1} (\y_n - \MU_n) + \log (\det(\CC_n)) \Big).
\end{align}

\subsection{The Channel Estimation Problem is Ambiguous}
\label{sec:ambiguity}

However, the three channels $f$, $\g$, and $\h$ are not jointly identifiable from \eqref{ML} due to a phase ambiguity between the user-repeater and the repeater-\gls{ap} channels. Mathematically, for any $\psi \in \RRR$, define $f' = f e^{-j \psi}$ and $\h' = \h e^{j \psi}$. Then,
\begin{align}
    \nonumber
    \g + \alpha_n f' \h' & = \g  + \alpha_n f e^{-j \psi} \h e^{j \psi} = \g + \alpha_n f \h,
    \\
    \h' (\h')^H & = \h e^{j \psi} \h^H e^{-j \psi} = \h \h^H,
\end{align}
implying $\MU_n(f',\g,\h') = \MU_n(f,\g,\h)$ and $\CC_n(\h') = \CC_n(\h)$. Thus, $\{ f, \h \}$ and $\{ f', \h' \}$ yield the same likelihood for any $\psi$, meaning that \eqref{ML} has infinitely many solutions. Consequently, $f$ and $\h$ are only identifiable up to a common phase shift $\psi$.

Further, at least two repeater gains $\{ \alpha_n \}$ must be distinct to avoid an additional complex-valued scale ambiguity. Specifically, let $\alpha_n = \alpha, \ \forall n$ and take any $\delta \in \C$ and $\psi \in \RRR$. For
\begin{align}
    \label{amb}
    f' = (f + \delta) e^{-j \psi},\ \g' = \g - \alpha \delta \h,\ \h' = \h e^{j \psi},
\end{align}
it follows that
\begin{align}
    \nonumber
    \g' + \alpha f' \h' & = \g - \alpha \delta \h + \alpha (f+\delta) e^{-j \psi} \h e^{j \psi} = \g + \alpha f \h,
    \\
    \h' (\h')^H & = \h e^{j \psi} \h^H e^{-j \psi} = \h \h^H.
\end{align}
That is, $\MU_n(f',\g',\h') = \MU_n(f,\g,\h)$ and $\CC_n(\h') = \CC_n(\h)$. A scalar $\delta$ with this property only exists if all $\{ \alpha_n \}$ are equal.

\section{Parsimonious Channel Parameterizations}
\label{sec:reparam}

In this section, we present parsimonious channel parameterizations that yield identifiable maximum-likelihood problems. The phase ambiguity outlined in Section \ref{sec:ambiguity} fundamentally limits us to estimate $f$ and $\h$ up to a common phase shift $\psi$, and any parsimonious parameterization must be independent of this phase shift. The user-\gls{ap} channel $\g$ is always identifiable when $\tau_\text{p} \geq 2$ and at least two $\{ \alpha_n \}$ are distinct (to overcome the scale ambiguity $\delta$).

Ideally, with an infinite coherence time and $\tau_\text{p} \rightarrow \infty$, we can identify $\{ f e^{-j \psi}, \g, \h e^{j \psi} \}$ as follows:
\begin{enumerate}
    \item Turn off the repeater ($\alpha_n=0$) and estimate $\g$ as in any conventional \gls{mimo} system. This yields a consistent estimate of $\g$.
    \item Let the user be silent ($\phi_n = 0$) and use a constant repeater gain ($\alpha_n = \alpha$). Listening to the repeater noise and forming the sample covariance matrix gives a consistent estimate of $\h \h^H$ from which $\h e^{j \psi}$ can be identified.
    \item Turn on the user and the repeater. From step 1) we know $\g$ and from step 2) the covariance matrix is known. Thus, by subtracting the $\g$-dependent part of the mean and applying pre-whitening, we now observe $f e^{-j \psi}$ scaled by known constants in white complex Gaussian noise, from which a consistent estimate of $f e^{-j \psi}$ can be obtained.
\end{enumerate}

Next, we present a reparameterization for which estimators can be determined in closed form with finite $\tau_\text{p} \geq 2$.

\subsection{Identifiability of $\g$ and $f \h$}
\label{sec:ident_gb}

The phase ambiguity is resolved by introducing the \emph{cascaded} user-repeater-AP channel $\bb \triangleq f \h$. That is, the parameters $\{ \g, \bb \}$ are identifiable as long as $\tau_\text{p} \geq 2$ and at least two $\{ \alpha_n \}$ are distinct (to avoid the $\delta$ ambiguity). We can make this mathematically precise by collecting the mean vectors $\MU_n = \sqrt{\rho} (\g + \alpha_n \bb) \phi_n$ in the matrix 
\begin{align}
    \label{mueq}
    \begin{bmatrix}
        \MU_1 & \dots & \MU_{\tau_\text{p}}
    \end{bmatrix}
    =
    \sqrt{\rho}
    \begin{bmatrix}
        \g & \bb
    \end{bmatrix}
    \underbrace{
    \begin{bmatrix}
        \phi_1 & \dots & \phi_{\tau_\text{p}}
        \\
        \alpha_1 \phi_1 & \dots & \alpha_{\tau_\text{p}} \phi_{\tau_\text{p}}
    \end{bmatrix}}_{\triangleq \LAMBDA}.
\end{align}
The channels $\{ \g, \bb \}$ can be reconstructed from the mean vectors if and only if \eqref{mueq} has a unique solution. A unique solution exists if the matrix $\LAMBDA$ has full row rank, which it has exactly if $\tau_\text{p} \geq 2$ and at least two $\{ \alpha_n \}$ are distinct.

Since $\LAMBDA$ is known at the \gls{ap}, we can reconstruct $\g$ and $\bb$ from the means $\{ \MU_n \}$ by solving \eqref{mueq}:
\begin{align}
    \label{gb_recon}
    \begin{bmatrix}
            \g & \bb
    \end{bmatrix}
    =
    \begin{bmatrix}
        \MU_1 & \dots & \MU_{\tau_\text{p}}
    \end{bmatrix}
    \LAMBDA^T (\LAMBDA \LAMBDA^T)^{-1} / \sqrt{\rho}.
\end{align}

However, note that $\{ \g,\bb \}$ do not completely parameterize the likelihood because the covariance matrices $\{\CC_n\}$ also depend on $\h \h^H$. For the general case $\bb \neq \0$, define $r \triangleq \|\h\|^2$. Then, since $\bb = f\h$, we have $\h \h^H = r \bb \bb^H / \|\bb\|^2$. Thus, the complete likelihood can be parameterized by the unknowns $\{ \g, \bb, r \}$. The corresponding maximum-likelihood objective remains on the form \eqref{llh}, but now with
\begin{align}
    \MU_n(\g,\bb) & = \sqrt{\rho} (\g + \alpha_n \bb) \phi_n,
    \\
    \CC_n(\bb,r) & = \alpha_n^2 \sigma^2 r \bb\bb^H / \| \bb \|^2 + \II_M.
\end{align} 

\subsection{Identifiability of $f$ and $\g$ for Known $\h$}
\label{sec:ident_fg}

The user-repeater channel $f$ and the user-AP channel $\g$ are jointly identifiable if the repeater-AP channel $\h$ is known (again, we must have $\tau_\text{p} \geq 2$ and at least two distinct $\{ \alpha_n \}$). This is, for example, the case in an (idealistic) line-of-sight scenario with known \gls{ap} and repeater positions. Since one of the two antennas of a dual-antenna repeater is typically mounted towards the \gls{ap}, the line-of-sight component will be strong in the repeater-\gls{ap} channel. Thus, $\h$ could be approximately line-of-sight even in a practical scenario with multipath propagation. 

The maximum-likelihood objective remains on the form \eqref{llh}, but the log-det term can be removed since $\{ \CC_n \}$ are known.

\section{Methods for Channel Estimation}
\label{sec:methods}

In this section, we derive channel estimates for the identifiable cases in \Cref{sec:ident_gb} and \Cref{sec:ident_fg}. In what follows, we assume constant-modulus pilots (without loss of generality, say $\phi_n = 1,\ \forall n$). This is not necessarily optimal, but we leave the problem of designing optimal pilots for future work.

\subsection{Estimating $\g$ and $\bb = f\h$}
\label{sec:gb}

The maximum-likelihood objective is nonlinear since $\bb$ enters both the mean and the covariance, making it challenging to find a joint solution for $\g$ and $\bb$. However, in the absence of repeater noise ($\sigma^2 = 0$), we have $\CC_n = \II_M$ and closed-form maximum-likelihood estimates of $\g$ and $\bb$ can be derived.
\begin{proposition}
    \label{prop:mingb}
    If $\tau_\text{p} \geq 2$ and at least two $\{\alpha_n\}$ are distinct, then the closed-form solutions for $\g$ and $\bb$ to the maximum-likelihood objective \eqref{llh} without repeater noise ($\sigma^2 = 0$), are
    \begin{align}
        \label{hat_g}
        \hat\g & = \dfrac{\left( \sum_{n=1}^{\tau_{\text{p}}} \alpha_n^2 \right) \mybar\y - \mybar\alpha \left( \sum_{n=1}^{\tau_{\text{p}}} \alpha_n \y_n \right)}{\tau_\text{p} \sqrt{\rho} \sum_{n=1}^{\tau_{\text{p}}} \alpha_n^2 - \sqrt{\rho} \mybar\alpha^2},
        \\
        \label{hat_b}
        \hat\bb & = \dfrac{\tau_\text{p} \sum_{n=1}^{\tau_{\text{p}}} \alpha_n \y_n - \mybar\alpha \mybar\y}{\tau_\text{p} \sqrt{\rho} \sum_{n=1}^{\tau_{\text{p}}} \alpha_n^2 - \sqrt{\rho} \mybar\alpha^2},
    \end{align}
    where $\mybar\alpha = \sum_{n=1}^{\tau_{\text{p}}} \alpha_n$ and $\mybar\y = \sum_{n=1}^{\tau_{\text{p}}} \y_n$.
\end{proposition}
\begin{proof}
    Differentiating \eqref{llh} with respect to $\g^*$ and $\bb^*$ (using Wirtinger derivatives), and solving the resulting equation system, gives \eqref{hat_g} and \eqref{hat_b}. Details are left out to save space.
\end{proof}

Since $\CC_n = \II_M$ when there is no repeater noise, \eqref{hat_g}-\eqref{hat_b} are also least-squares estimates. The same expressions may also be interpreted as unweighted least-squares estimates in the noisy repeater case; however, they are not exact maximum-likelihood estimates in this case.

Further, by replacing $\{ \MU_n \}$ with $\{ \y_n \}$ in \eqref{gb_recon}, the right-hand side becomes the least-squares solution for the noise-free repeater case and hence coincides with the solutions \eqref{hat_g}-\eqref{hat_b}. That is, another interpretation of the maximum-likelihood solutions is that we estimate the means as $\hat\MU_n = \y_n$ and reconstruct $\g$ and $\bb$ from these estimates.

\subsection{Estimating $f$ and $\g$ for Known $\h$}
\label{sec:fg}

When $\h$ is known, we can derive closed-form maximum-likelihood solutions for  $f$ and  $\g$.

\begin{proposition}
    \label{prop:minfg}
    Assume that $\h \neq \0$ is known, $\tau_\text{p} \geq 2$, and that at least two $\{\alpha_n\}$ are distinct. Then, the closed-form solutions for $f$ and $\g$ to the maximum-likelihood objective in \eqref{llh} are given by \eqref{hatf} and \eqref{hatg} presented at the top of the next page, where we use $\mybar\CC \triangleq \left( \sum_{n=1}^{\tau_\text{p}} \CC_n^{-1} \right)^{-1}$.
    \begin{figure*}[t!]
        \begin{align}
            \label{hatf}
            \hat f & = \dfrac{\sum_{n=1}^{\tau_{\text{p}}} \alpha_n \h^H \CC_n^{-1} \y_n -  \big( \sum_{n=1}^{\tau_{\text{p}}} \alpha_n \h^H \CC_n^{-1} \big) \mybar\CC \big( \sum_{n=1}^{\tau_{\text{p}}} \CC_n^{-1} \y_n \big)}{\sqrt{\rho} \sum_{n=1}^{\tau_{\text{p}}} \alpha_n^2 \h^H \CC_n^{-1} \h - \sqrt{\rho} \big( \sum_{n=1}^{\tau_{\text{p}}} \alpha_n \h^H \CC_n^{-1} \big) \mybar\CC \big( \sum_{n=1}^{\tau_{\text{p}}} \alpha_n \CC_n^{-1} \h \big)},
        \end{align}
        \begin{align}
            \label{hatg}
            \hat\g = \dfrac{\mybar\CC \sum_{n=1}^{\tau_{\text{p}}} \CC_n^{-1} \y_n}{\sqrt{\rho}} + \dfrac{\mybar\CC \big( \sum_{n=1}^{\tau_{\text{p}}} \alpha_n \CC_n^{-1} \h \big)  \Big( \big( \sum_{n=1}^{\tau_{\text{p}}} \alpha_n \h^H \CC_n^{-1} \big) \mybar\CC \big( \sum_{n=1}^{\tau_{\text{p}}} \CC_n^{-1} \y_n \big) - \sum_{n=1}^{\tau_{\text{p}}} \alpha_n \h^H \CC_n^{-1} \y_n \Big)}{ \sqrt{\rho} \sum_{n=1}^{\tau_{\text{p}}} \alpha_n^2 \h^H \CC_n^{-1} \h - \sqrt{\rho} \big( \sum_{n=1}^{\tau_{\text{p}}} \alpha_n \h^H \CC_n^{-1} \big) \mybar\CC \big( \sum_{n=1}^{\tau_{\text{p}}} \alpha_n \CC_n^{-1} \h \big)}.
        \end{align}
        \hrulefill
    \end{figure*}
\end{proposition}
\begin{proof}
    Omitted; same idea as the proof of~\Cref{prop:mingb}.
\end{proof}

Unlike Section \ref{sec:gb}, these estimators are maximum-likelihood solutions in general, not only for a noise-free repeater.

\section{Fisher Information Matrix and CRLBs}
\label{sec:CRLB}

In this section, we calculate the \gls{fim} for estimating $f$, $\g$, and $\h$. From the \gls{fim}, we obtain (generalized) CRLBs for the parsimonious parameterizations.

\subsection{Fisher Information Matrix}
Here, we derive the \gls{fim} for estimating $f$, $\g$, and $\h$ from \eqref{py}. We split all three channels into real and imaginary parts ($f = f_\mathcal{R} + j f_\mathcal{I}$, $\g = \g_\mathcal{R} + j \g_\mathcal{I}$, $\h = \h_\mathcal{R} + j \h_\mathcal{I}$), and define
\begin{align}
    \label{theta}
    \THeta =
    \begin{bmatrix}
        f_\mathcal{R}
        &
        f_\mathcal{I}
        &
        \g_\mathcal{R}^T
        &
        \g_\mathcal{I}^T
        &
        \h_\mathcal{R}^T
        &
        \h_\mathcal{I}^T
    \end{bmatrix}^T
    \in \RRR^{4M+2}.
\end{align}
The \gls{fim} can be partitioned as
\begin{align}
    \label{FIM}
    \J_{\THeta} & =
    \begin{bmatrix}
        \J_{ff} & \J_{f\g} & \J_{f\h}
        \\
        \J_{f\g}^T & \J_{\g\g} & \J_{\g\h}
        \\
        \J_{f\h}^T & \J_{\g\h}^T & \J_{\h\h}
    \end{bmatrix}
    \in \RRR^{(4M+2) \times (4M+2)};
\end{align}
we derive all blocks in the following proposition.
\begin{proposition}
    \label{prop:FIM}
    The \gls{fim} of the parameter vector $\THeta$ in \eqref{theta} is given by $\J_{\THeta}$ in \eqref{FIM}. With $\gamma_n \triangleq 1 / (1+\alpha_n^2 \sigma^2 \| \h \|^2)$ we have:
    \begin{align}
        \label{eq:J_ff}
        \J_{f f} = 2 \rho \| \h \|^2 \sum_{n=1}^{\tau_\text{p}} \alpha_n^2 \gamma_n \II_2,
    \end{align}
    \begin{align}
        \J_{f \g} = 2 \rho \sum_{n=1}^{\tau_\text{p}} \alpha_n \gamma_n
        \begin{bmatrix}
            \h_\mathcal{R}^T & \h_\mathcal{I}^T
            \\
            - \h_\mathcal{I}^T & \h_\mathcal{R}^T
        \end{bmatrix},
    \end{align}
    \begin{align}
        \J_{f \h} = 2 \rho \sum_{n=1}^{\tau_\text{p}} \alpha_n^2 \gamma_n
        \begin{bmatrix}
            f_\mathcal{R} \h_\mathcal{R}^T + f_\mathcal{I} \h_\mathcal{I}^T & f_\mathcal{R} \h_\mathcal{I}^T - f_\mathcal{I} \h_\mathcal{R}^T
            \\
            f_\mathcal{I} \h_\mathcal{R}^T - f_\mathcal{R} \h_\mathcal{I}^T & f_\mathcal{R} \h_\mathcal{R}^T + f_\mathcal{I} \h_\mathcal{I}^T
        \end{bmatrix},    
    \end{align}
    \begin{align}
        \nonumber
        \J_{\g \g} & = 2 \rho \Bigg( \tau_{\text{p}} \II_{2M} - \sigma^2 \sum_{n=1}^{\tau_\text{p}} \alpha_n^2 \gamma_n
        \\
        & \qquad \quad \times
        \begin{bmatrix}
            \h_\mathcal{R} \h_\mathcal{R}^T + \h_\mathcal{I} \h_\mathcal{I}^T & \h_\mathcal{R} \h_\mathcal{I}^T - \h_\mathcal{I} \h_\mathcal{R}^T
            \\
            \h_\mathcal{I} \h_\mathcal{R}^T - \h_\mathcal{R} \h_\mathcal{I}^T & \h_\mathcal{R} \h_\mathcal{R}^T + \h_\mathcal{I} \h_\mathcal{I}^T
        \end{bmatrix}
        \Bigg),
    \end{align}
    $\J_{\g \h}$ and $\J_{\h \h}$ are presented in \eqref{eq:J_gh} and \eqref{eq:J_hh} on the next page.
    \begin{figure*}[t!]
        \begin{align}
            \label{eq:J_gh}
            \nonumber
            & \J_{\g \h} = 2 \rho \sum_{n=1}^{\tau_\text{p}} \Bigg( \alpha_n 
            \begin{bmatrix}
                f_\mathcal{R} \II_M & -f_\mathcal{I} \II_M
                \\
                f_\mathcal{I} \II_M & f_\mathcal{R} \II_M
            \end{bmatrix}
            - \sigma^2 \alpha_n^3 \gamma_n
            \\
            & \qquad \quad \times
            \begin{bmatrix}
                f_\mathcal{R} (\h_\mathcal{R} \h_\mathcal{R}^T + \h_\mathcal{I} \h_\mathcal{I}^T)  +  f_\mathcal{I} (\h_\mathcal{R} \h_\mathcal{I}^T - \h_\mathcal{I} \h_\mathcal{R}^T) & f_\mathcal{R} (\h_\mathcal{R} \h_\mathcal{I}^T - \h_\mathcal{I} \h_\mathcal{R}^T) -  f_\mathcal{I} (\h_\mathcal{R} \h_\mathcal{R}^T + \h_\mathcal{I} \h_\mathcal{I}^T)
                \\
                f_\mathcal{R} (\h_\mathcal{I} \h_\mathcal{R}^T - \h_\mathcal{R} \h_\mathcal{I}^T)  +  f_\mathcal{I} (\h_\mathcal{R} \h_\mathcal{R}^T + \h_\mathcal{I} \h_\mathcal{I}^T) & f_\mathcal{R} (\h_\mathcal{R} \h_\mathcal{R}^T + \h_\mathcal{I} \h_\mathcal{I}^T) +  f_\mathcal{I} (\h_\mathcal{R} \h_\mathcal{I}^T - \h_\mathcal{I} \h_\mathcal{R}^T)
            \end{bmatrix}
            \Bigg),
        \end{align}
        \begin{align}
            \label{eq:J_hh}
            \nonumber
            & \J_{\h \h} = 2 \rho |f|^2 \sum_{n=1}^{\tau_\text{p}} \Bigg( \alpha_n^2 \II_{2M}
            - \sigma^2 \alpha_n^4 \gamma_n
            \begin{bmatrix}
                \h_\mathcal{R} \h_\mathcal{R}^T + \h_\mathcal{I} \h_\mathcal{I}^T & \h_\mathcal{R} \h_\mathcal{I}^T - \h_\mathcal{I} \h_\mathcal{R}^T
                \\
                \h_\mathcal{I} \h_\mathcal{R}^T - \h_\mathcal{R} \h_\mathcal{I}^T & \h_\mathcal{R} \h_\mathcal{R}^T + \h_\mathcal{I} \h_\mathcal{I}^T
            \end{bmatrix}
            \Bigg)
            \\
            & \ + 2 \sigma^4 \sum_{n=1}^{\tau_\text{p}} \alpha_n^4 \gamma_n \Bigg( \| \h \|^2 \II_{2M} +
            \begin{bmatrix}
                (1 - \alpha_n^2 \sigma^2 \| \h \|^2) \gamma_n \h_\mathcal{R} \h_\mathcal{R}^T - \h_\mathcal{I} \h_\mathcal{I}^T & \h_\mathcal{I} \h_\mathcal{R}^T + (1 - 2 \alpha_n^2 \sigma^2 \gamma_n \| \h \|^2) \h_\mathcal{R} \h_\mathcal{I}^T
                \\
                \h_\mathcal{R} \h_\mathcal{I}^T + (1 - 2 \alpha_n^2 \sigma^2 \gamma_n \| \h \|^2) \h_\mathcal{I} \h_\mathcal{R}^T & (1 - \alpha_n^2 \sigma^2 \| \h \|^2) \gamma_n \h_\mathcal{I} \h_\mathcal{I}^T - \h_\mathcal{R} \h_\mathcal{R}^T
            \end{bmatrix}
            \Bigg).
        \end{align}
        \hrulefill
    \end{figure*}
\end{proposition}
\begin{proof}
    See Appendix.
\end{proof}

The \gls{fim} $\J_{\THeta}$ is rank-deficient due to the phase ambiguity between $f$ and $\h$ (see $\psi$ in Section~\ref{sec:ambiguity}). A detailed characterization of its null space is outside the scope of this work.

\subsection{CRLB for the Direct and Cascaded Channels $\g$ and $\bb$}

Here, we derive the CRLB for jointly estimating $\g$ and $\bb$. Due to the rank-deficiency of the \gls{fim} we have to consider the generalized CRLB. Define the function $\pphi(\THeta)$, which transforms $\THeta$ to the real and imaginary parts of $\g$ and $\bb$:
\begin{align}
    \pphi(\THeta) =
    \begin{bmatrix}
        \g_\mathcal{R}
        \\
        \g_\mathcal{I}
        \\
        \bb_\mathcal{R}
        \\
        \bb_\mathcal{I}
    \end{bmatrix}
    =
    \begin{bmatrix}
        \g_\mathcal{R}
        \\
        \g_\mathcal{I}
        \\
        f_\mathcal{R} \h_\mathcal{R} - f_\mathcal{I} \h_\mathcal{I}
        \\
        f_\mathcal{R} \h_\mathcal{I} + f_\mathcal{I} \h_\mathcal{R}
    \end{bmatrix},
\end{align}
where $\bb_\mathcal{R}$ and $\bb_\mathcal{I}$ are the real and imaginary parts of $\bb$. The Jacobian of $\pphi(\THeta)$ with respect to $\THeta$ is
\begin{align}
    \U =
    \begin{bmatrix}
        \0 & \0 & \II_M & \0 & \0 & \0
        \\
        \0 & \0 & \0 & \II_M & \0 & \0
        \\
        \h_\mathcal{R} & - \h_\mathcal{I} & \0 & \0 & f_\mathcal{R} \II_M & - f_\mathcal{I} \II_M
        \\
        \h_\mathcal{I} & \h_\mathcal{R} & \0 & \0 & f_\mathcal{I} \II_M & f_\mathcal{R} \II_M
    \end{bmatrix}.
\end{align}
Provided that $\U ( \II - \J_{\THeta} \J_{\THeta}^{\dagger} ) = \0$, the generalized CRLB is given by $\U \J_{\THeta}^{\dagger} \U^T$ \cite{stoica01TSP}. Under the assumptions in Section~\ref{sec:ident_gb}, the aforementioned condition is satisfied. Indeed, for any $\mathrm{d}\THeta\in\nul(\J_{\THeta})$, the Slepian--Bangs quadratic form implies $\mathrm{d}\MU_n=\0,\ \forall n$. Using two indices $n$ and $m$ such that $\alpha_n\neq\alpha_m$ gives $\mathrm{d}\bb=\h\,\mathrm{d}f+f\,\mathrm{d}\h=\0$, and consequently $\mathrm{d}\g=\0$. Hence, $\U\,\mathrm{d}\THeta=\0$ for every $\mathrm{d}\THeta\in\nul(\J_{\THeta})$, which proves the condition. Hence, for any unbiased estimator:
\begin{align}
    \EEE \{ \| \hat{\g} - \g \|^2 \} & \geq \trace\{ [\U \J_{\THeta}^{\dagger} \U^T]_{1:2M,1:2M} \},
    \\
    \EEE \{ \| \hat{\bb} - \bb \|^2 \} & \geq \trace\{ [\U \J_{\THeta}^{\dagger} \U^T]_{2M+1:4M,2M+1:4M} \}.
\end{align}

\subsection{CRLB for $f$ and $\g$ with Known $\h$}
The \gls{fim} for estimating $f$ and $\g$ with a known channel $\h$ is given by the top left $(2M+2) \times (2M+2)$ block of \eqref{FIM}; thus, for any unbiased estimator:
\begin{align}
    \EEE \{ |\hat{f} - f|^2 \} & \geq \trace \{ (\J_{ff} - \J_{f\g} \J_{\g\g}^{-1} \J_{f\g}^T)^{-1} \},
    \\
    \EEE \{ \| \hat{\g} - \g \|^2 \} & \geq \trace \{ (\J_{\g\g} - \J_{f\g}^T \J_{ff}^{-1} \J_{f\g})^{-1} \}.
\end{align}

\section{Conclusions and Future Work}

We have studied channel estimation in a single-cell repeater-assisted \gls{mimo} system. Unlike previous work, we considered estimation of the \emph{individual} channels (user-\gls{ap}, user-repeater, and repeater-\gls{ap}), rather than the \emph{composite} channel. We noted that all individual channels are not jointly identifiable due to a phase ambiguity between the user-repeater and repeater-\gls{ap} channels. We derived closed-form maximum-likelihood estimators for identifiable channel parameterizations and calculated the corresponding CRLBs. Further research is required to extend our results to multi-repeater scenarios. Extending the results to Bayesian estimation is another interesting direction. 

\section*{Appendix: Proof of~\Cref{prop:FIM}}
\label{proof:FIM}

The Fisher information for two parameters $\theta_i$ and $\theta_j$ of $\THeta$, i.e., the $(i,j)$th element of $\J_{\THeta}$, is given by the Slepian--Bangs formula for complex Gaussian models \cite[Eq. (15.52)]{Kay93}:
\begin{align}
    \label{FI}
    \nonumber
    J_{ij} & = \sum_{n=1}^{\tau_{\text{p}}} \Bigg( 2 \mathcal{R} \Bigg\{ \dfrac{\partial \MU_n^H}{\partial \theta_i} \CC_n^{-1} \dfrac{\partial \MU_n}{\partial \theta_j} \Bigg\}
    \\
    & \qquad \qquad + \trace \Bigg\{ \CC_n^{-1} \dfrac{\partial \CC_n}{\partial \theta_i} \CC_n^{-1} \dfrac{\partial \CC_n}{\partial \theta_j} \Bigg\} \Bigg).
\end{align}
The required derivatives are $\partial \MU_n / \partial f_{\mathcal{R}} = \sqrt{\rho} \alpha_n \h$, $\partial \MU_n/ \partial f_{\mathcal{I}} = j \sqrt{\rho} \alpha_n \h$, $\partial \MU_n / \partial g_{\mathcal{R},m} = \sqrt{\rho} \e_m$, $\partial \MU_n / \partial g_{\mathcal{I},m} = j \sqrt{\rho} \e_m$, $\partial \MU_n / \partial h_{\mathcal{R},m} = \sqrt{\rho} \alpha_n f \e_m$, and $\partial \MU_n / \partial h_{\mathcal{I},m} = j \sqrt{\rho} \alpha_n f \e_m$, $\partial \CC_n / \partial h_{\mathcal{R},m} = \alpha_n^2 \sigma^2 (\e_m \h^H + \h \e_m^T)$ and $\partial \CC_n / \partial h_{\mathcal{I},m} = \alpha_n^2 \sigma^2 (j \e_m \h^H -j \h \e_m^T)$, where $\e_m$ is the $m$th column of the identity matrix $\II_M$. Further, $\partial \MU_n^H / \partial \theta_i = (\partial \MU_n / \partial \theta_i)^H$. Since $\{ \CC_n \}$ do not depend on $f$ or $\g$, those derivatives equal zero and the second term of \eqref{FI} only contributes to $\J_{\h\h}$. Further algebra gives all $\{J_{ij}\}$, which are collected in matrices to get~\eqref{eq:J_ff}-\eqref{eq:J_hh}.

\bibliographystyle{IEEEtran}
\bibliography{refs}

\end{document}